\documentclass[11pt]{article}

\usepackage[a4paper,margin=1in]{geometry}

\usepackage{amsmath}
\usepackage{amssymb}
\usepackage{bm}
\usepackage{cite}
\usepackage[hidelinks]{hyperref}

\numberwithin{equation}{section}

\usepackage{titlesec}
\usepackage{graphicx} 

\newcommand{\DxWidth}{0.5\linewidth} 

\title{Geometrical Theory of Bend}
\date{}
\author{Denis Karpov}

\begin{document}

\maketitle

\begin{abstract}
This theory isolates nonadiabatic loss arising from the geometric phase in integrated photonic bends with continuously varying curvature. Whereas conventional coupled-mode theory uses inclusion criteria our exclusion criterion captures coupling out from the fundamental mode to its orthogonal complement. The formalism incorporates shortcuts to adiabaticity and adiabatic methods for varying curvature bend design. We also establish the connection between this formulation and Berry’s transitionless-tracking approach. We derive a rescaling rule which guides the choice of bend scale for loss and phase matching in interferometers and ring resonators. The rescaling rule allows us to build a “factory” of matched bends in which nonadiabatic loss is interferometric in nature and therefore cannot be predicted by simply rescaling the bend radius. We applied method to multimode and single-mode waveguides. Full three-dimensional FDTD simulations confirm the loss trends predicted by the theory.  It provides a length-matching workflow for demanding photonic components, such as AWGs, multiport HOM interferometers, ring lattices and generalized Mach-Zehnder interferometers.

\end{abstract}

\section{Introduction}

Low-loss photonic integrated circuits require control of propagation,
bend radiation, and mode mismatch, especially in quantum circuits and
energy-efficient routing networks where excess losses accumulate.
Arrayed waveguide gratings, multiport Hong--Ou--Mandel interferometers,
generalized Mach--Zehnder interferometers, and interferometric switches
often require bends of different angles and lengths for precise path
matching and high-visibility interference
\cite{Taballione2019,Kovaios2023,Armin2023,Shang2017,Xu2013,Silverstone2014}.
Rapid bend-loss estimates complement length-matching algorithms
\cite{Zhou2024APR,Wu2025DelayMatching} and avoid a full 3D simulation
for every candidate curve. Routing beyond standard S-bends, $90^\circ$
turns, and Manhattan layouts improves placement flexibility and can
reduce chip area and excess path length.

Curved waveguides can be modeled using conformal transformations and
equivalent-index models \cite{HeiblumHarris1975,Shi}, finite-difference
eigenmode calculations \cite{Vogelbacher2019}, coupled-mode formulations
\cite{Yariv1973,Huang1994,Marcuse1991,SnyderLove1983,Marcuse1971}, and
variational methods \cite{Vahala,Bahadory}. In large SiN layouts, the
index contrast can limit the accuracy of beam propagation methods,
while the larger bend sizes relative to silicon make 3D FDTD costly
in runtime and memory. The proposed method is parallelized for
distributed-memory clusters and cloud platforms.

The alternative eigenmode expansion methods (EME) \cite{Gallagher2003} does not explicitly separate the total loss into adiabatic and nonadiabatic contributions. A practical challenge in using EME for varying curve bends is that resolving rapid changes in the local modal fields requires finer longitudinal discretization, increasing computational cost. The appropriate discretization density depends on the rate of modal variation and generally must be established through convergence testing or changing in runtime.

Accurate phase matching in waveguides requires accounting for both dynamical and geometric phase. In bends, tapers, and other slowly varying sections, the local propagation constant determines the dynamical phase, while the trajectory of the local eigenmode in parameter space determines the geometric (Berry) phase. Two paths with matched dynamical optical lengths can therefore retain a residual phase difference.

Three loss mechanisms are relevant for varying-curvature bends and contribute to the excess loss, $L_{\mathrm{excess}}$. Here, $L_{\mathrm{excess}}$ is defined as the total loss after subtracting the propagation loss of an equivalent-length straight waveguide, whose main contribution is usually sidewall roughness. Let $s$ denote the arc length and $\kappa(s)$ the curvature, so that $L_{\mathrm{excess}}$ isolates only the bend-induced loss \cite{Vahala, Bahadory}.

\begin{equation}
L_{\mathrm{excess}}
=
L_{\mathrm{step}}
+
L_{\mathrm{ad}}(R)
+
L_{\mathrm{na}}\!\left(\frac{d\kappa}{ds}, \frac{d^2\kappa}{ds^2},...\right)
\end{equation}

An abrupt curvature step at a straight-to-bend interface causes mode
mismatch loss $L_{\mathrm{step}}$. The power coupled into the desired
bend mode is the squared magnitude of the normalized modal overlap.

A constant-curvature bend incurs radiative loss $L_{\mathrm{ad}}$,
determined by the imaginary part of the local propagation constant.
At a fixed bend angle, a larger radius reduces radiation per unit length
while lengthening the arc, which can offset the radiative-loss reduction
and increases the accumulated background propagation loss.

Convenient way to represent bend loss as imaginary part of angular propagation constant. Most of mode solvers give complex propagation constant $\tilde{\beta}=\beta-i\gamma$. If the curvature changes adiabatically, the mode follows the local bent-waveguide eigenmode, and the total radiative loss can be found by integrating the imaginary part of the local propagation constant along the propagation direction. Physically, this loss is analogous to tunneling leakage through a finite barrier: only a small fraction of the guided field escapes into the radiation continuum. Thus the bend radiation loss grows rapidly when \(R\) decreases, because the
evanescent barrier becomes thinner.

For Euler bend section of length \(s_b\), in which $\kappa = \alpha_E s$  adiabatic loss is:
\begin{equation}
\begin{aligned}[t]
&L_{\mathrm{ad}} = \int_0^{s_b} \gamma[R(s)]\,ds =
\\
&\quad \frac{1}{\alpha_E}\int_0^{\kappa_b}\gamma[\kappa]\,d\kappa
= 2\theta_b R_b^2\int_0^{\kappa_b}\gamma[\kappa]\,d\kappa.
\label{eq:ag-loss}
\end{aligned}
\end{equation}

For a fixed final curvature \(\kappa_b\), the curvature representation explicitly shows that the accumulated radiative loss scales as \(1/\alpha_E\), we used  definition of curvature $\frac{\mathrm{d}\theta}{\mathrm{d}s}=\kappa(s)$ above, where $\theta$ represent angle. For fixed angle the last expression above demonstrate competitive impact of length of bend encoded in $2\theta_b R_b^2$ and it is radiative loss $\int_{0}^{\kappa_b}
\gamma[\kappa]  \,d\kappa$. In angular units the loss is represented as:

\[
L_{\mathrm{ad}}
=
\int_{0}^{\theta_b}
\frac{\gamma\!\left[\kappa(\theta)\right]}
{\kappa(\theta)}
\,\mathrm{d}\theta =
\frac{1}{\sqrt{2\alpha_E}}
\int_{0}^{\theta_b}
\frac{
\gamma\!\left[\kappa(\theta)\right]}
{
\sqrt{\theta}
}
\,\mathrm{d}\theta .
\]

An alternative strategy for reducing $L_{\mathrm{excess}}$ is to vary the curvature continuously from zero to the value associated with the acceptable critical bend radius, $R_{\mathrm{critical}}$. This naturally raises the fundamental question of how rapidly the curvature may be varied while preserving adiabatic propagation and suppressing non-adiabatic loss. Even when the curvature changes smoothly, the local fundamental mode varies continuously along the longitudinal coordinate, which produces a nonadiabatic source term in the orthogonal modal subspace.

\begin{equation}
L_{\mathrm{na}}\!\left(\frac{d\kappa}{ds}, \frac{d^2\kappa}{ds^2},...\right),
\end{equation}

In bends with varying curvature, continuous mode mismatch can couple
power from the fundamental mode into radiation, higher-order guided
modes, or backscattered fields.

Equation~\eqref{eq:ag-loss} assumes that the field follows the local
mode. Continuous coupled-mode theory provides a criterion for when
this assumption holds.

\begin{figure}[htbp]
        \centering
        \includegraphics[width=\DxWidth]{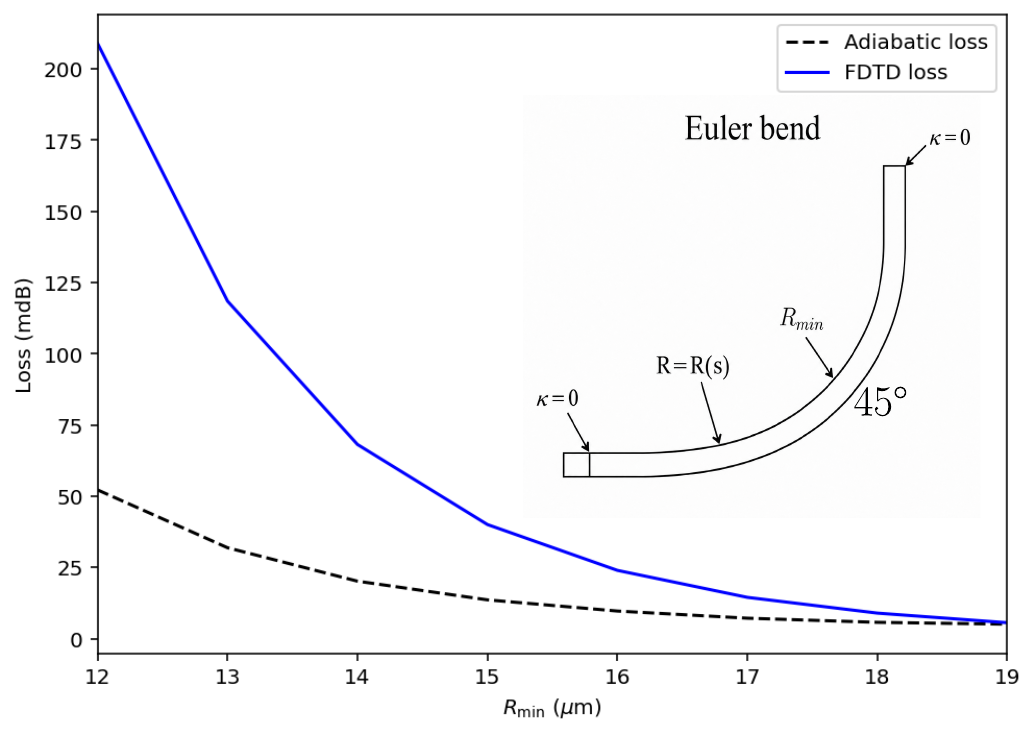}
        \caption{Adiabatic loss (black dashed curve) and total loss calculated using 3D FDTD (blue solid curve) as functions of the minimum bend radius $R_{\min}$ for single-mode waveguide 90° double-Euler symmetric bend (see insert).
}
    \label{fig:loss400_ad}
\end{figure}

\begin{figure}[htbp]
        \centering
        \includegraphics[width=\DxWidth]{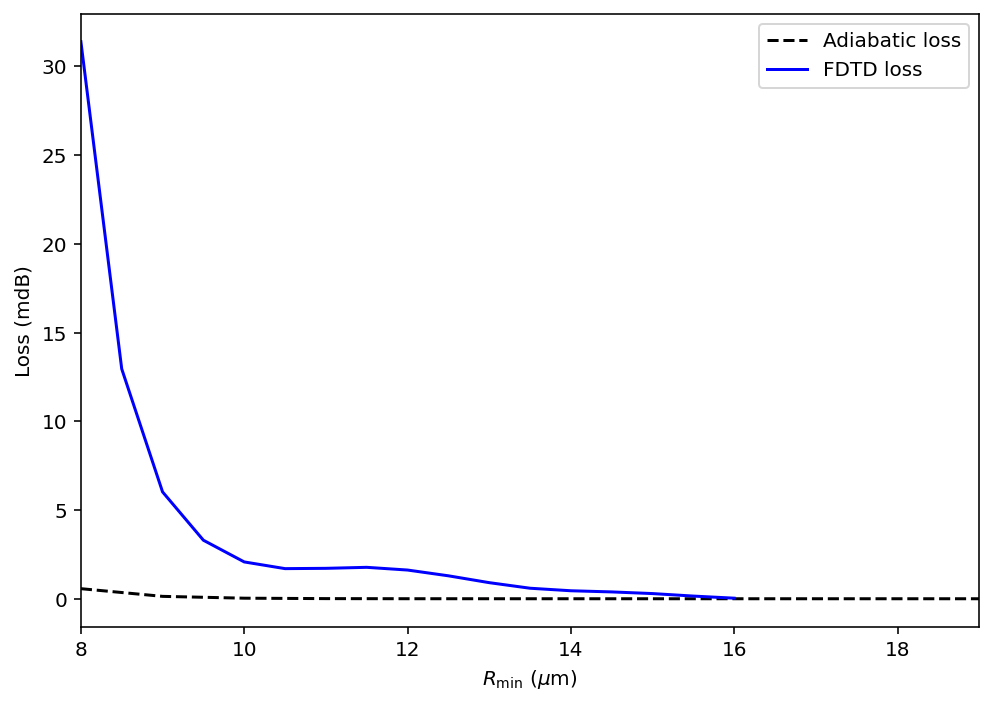}
        \caption{Adiabatic loss (black dashed curve) and total loss calculated using 3D FDTD (blue solid curve) as functions of the minimum bend radius $R_{\min}$ for multy-mode waveguide 90° double-Euler symmetric bend.}

    \label{fig:loss800_ad}
\end{figure}

Figures~\ref{fig:loss400_ad} and~\ref{fig:loss800_ad} compare the
adiabatic loss from Eq.~\eqref{eq:ag-loss} (black dashed curves) with
the total loss from 3D FDTD for 400- and 800-nm-thick SiN waveguides,
respectively. Both results are plotted versus the minimum radius
$R_{\min}$ of a symmetric $90^\circ$ double-Euler bend. For the 800-nm waveguide, adiabatic radiation is weak, and nonadiabatic
loss dominates at small $R_{\min}$. As $R_{\min}$ increases,
nonadiabatic coupling weakens and the FDTD loss approaches the
adiabatic prediction.

\section{Continuous coupled-mode theory in curvilinear coordinates}
\label{app:ccmt}

 Using continuous coupled-mode theory (CCMT) in curvilinear coordinates associated with Euler bend, Maxwell's
equations at a fixed frequency can be written in the generalized Hamiltonian form \cite{Yariv1973,Huang1994,Johnson2002} generalization  for curvilinear coordinates ~\cite{Skorobogatiy2002}:
\begin{equation}
    \hat J
    =
    \begin{pmatrix}
        0 & -\hat{\mathbf{s}}\times\\
        \hat{\mathbf{s}}\times & 0
    \end{pmatrix},
    \qquad
    \hat J^{-1}=\hat J,
\label{eq:Maxwell_flux_operator}
\end{equation}
is the Maxwell flux operator. Here, $\hat{\mathbf{s}}$ is the local
unit vector along the propagation direction.

The longitudinal propagation operator is introduced as
\begin{equation}
    \hat{\mathcal A}(\kappa)
    \equiv
    \hat J^{-1}\hat A(\kappa).
\label{eq:propagation_operator_definition}
\end{equation}
\begin{equation}
    \partial_s|\Psi(s)\rangle
    =
    i\hat{\mathcal A}(\kappa)|\Psi(s)\rangle.
\label{eq:Maxwell_propagation_equation}
\end{equation}
Where $\hat A$ is the operator entering the generalized Maxwell
eigenproblem \cite{Johnson2002} , whereas $\hat{\mathcal A}=\hat J^{-1}\hat A$ is the longitudinal propagation generator. Throughout this paper, every scalar product is defined to contain the Maxwell flux metric:
\begin{equation}
\begin{aligned}
\langle\Phi|\Psi\rangle_J
=
\int
\big[
&\mathbf E_{\Phi,t}^{*}\times\mathbf H_{\Psi,t}
+\mathbf E_{\Psi,t}\times\mathbf H_{\Phi,t}^{*}
\big]\cdot\hat{\mathbf s}\,d\Omega.
\end{aligned}
\label{eq:maxwell_flux_product}
\end{equation}
up to an overall normalization factor.

For each fixed value of the local curvature, the instantaneous Maxwell
modes satisfy the generalized eigenproblem
\begin{equation}
    \hat{\mathcal A}(\kappa)|\psi_n(\kappa)\rangle
    =
    \beta_n(\kappa)|\psi_n(\kappa)\rangle.
\label{eq:local_propagation_eigenproblem}
\end{equation}
When the longitudinal evolution is considered, the same local modes
and propagation constants are denoted by $|\psi_n(s)\rangle$ and
$\beta_n(s)$. In particular,
the notation $\langle\psi_n|$ already contains the flux metric
$\hat J$, which is therefore not written explicitly in subsequent
scalar products. All differential-geometric contributions are incorporated into the operator $\hat{\mathcal A}(\kappa)$. Consequently, the propagation equations retain the same formal structure, and the Maxwell flux operator and the associated scalar product can be written in their conventional form. It should nevertheless be kept in mind that, at each position along the curved waveguide, the local basis vectors rotate, while the corresponding differential operators and metric-dependent quantities vary with the longitudinal coordinate $s$ or associated curvature $\kappa$.

\section{Non-Hermitian evolution}

We consider a forward-propagating bend with only the fundamental mode
excited at the input. The field obeys
\[
i\partial_s|\Psi\rangle=\hat{\mathcal A}(s)|\Psi\rangle,
\qquad
\tilde{\beta}_\nu=\beta_\nu-i\gamma_\nu,
\]
We assume that the instantaneous fundamental mode is simple and that the local modes admit
a biorthogonal resolution,
$\langle\psi_\mu^L|\psi_\nu^R\rangle=\delta_{\mu\nu}$.
All local modes are evaluated at the curvature $\kappa(s)$.
Coupled-mode formulations for waveguides with leaky modes are discussed
in Refs.~\cite{BendChen2019,BendGuerra2022}.

We define the longitudinal coupling coefficients by
\begin{equation}
c_{\mu\nu}(s)
=\langle\psi_\mu^L|\partial_s\psi_\nu^R\rangle
=\kappa'(s)\langle\psi_\mu^L|\partial_\kappa\psi_\nu^R\rangle .
\label{eq:bch-source}
\end{equation}
The first index labels the receiving mode and the second labels the
source mode. Thus $c_{\nu 0}$ describes excitation of mode $\nu$ by
the fundamental mode, and $c_{0\nu}$ describes coupling back into the
fundamental mode.

Introducing the projectors
\[
P_b=|\psi_0^R\rangle\langle\psi_0^L|,
\qquad
Q_b=I-P_b,
\]
we decompose the field as
\begin{equation}
\begin{aligned}
|\Psi\rangle
&=a_0|\psi_0^R\rangle+|\psi_Q\rangle,\\
a_0
&=\langle\psi_0^L|\Psi\rangle,\\
|\psi_Q\rangle
&=Q_b|\Psi\rangle
=\sum_{\nu\ne 0}a_\nu|\psi_\nu^R\rangle .
\end{aligned}
\label{eq:decomp}
\end{equation}
where the correction $|\psi_Q\rangle$ is defined as the part of the field orthogonal to the instantaneous local fundamental mode.

We define geometrical coupling by specifying which superposition of complementary modes is excited out of the fundamental mode by  $|w\rangle$ and the feedback $\langle v|$ (strength of coupling back into fundamental mode), that quantities are main components of the theory:
\[
|w\rangle=Q_b|\partial_\kappa\psi_0^R\rangle,
\qquad
\langle v|=\langle\partial_\kappa\psi_0^L|Q_b .
\]
Along the bend
\[
\kappa'(s)|w\rangle
=Q_b|\partial_s\psi_0^R\rangle
=\sum_{\nu\ne 0}c_{\nu 0}(s)|\psi_\nu^R\rangle .
\]
With $h_0(s)=\tilde{\beta}_0(s)-i c_{00}(s)$, differentiation of
Eq.~\eqref{eq:decomp} gives
\begin{equation}
\begin{aligned}
i\frac{d a_0}{ds}
&=h_0a_0+i\kappa'(s)\langle v|\psi_Q\rangle,\\
i\frac{d}{ds}|\psi_Q\rangle
&=\bigl(\hat{\mathcal A}+i[\partial_s P_b,P_b]\bigr)|\psi_Q\rangle
  -i\kappa'(s)a_0|w\rangle ,
\label{eq:dynamic}
\end{aligned}
\end{equation}
where $[\partial_s P_b,P_b]$ represent commutator. The two directional coupling blocks have components
\begin{equation}
\begin{aligned}
(H_{Q0})_\nu
&=-i\kappa'(s)\langle\psi_\nu^L|w\rangle
=-i c_{\nu 0}(s),\\
(H_{0Q})_\nu
&=+i\kappa'(s)\langle v|\psi_\nu^R\rangle
=-i c_{0\nu}(s).
\end{aligned}
\end{equation}

Writing $\mathbf b=(a_\nu)_{\nu\ne 0}$ as a column, we obtain dynamic coupling mode equations
\begin{equation}
i\frac{d}{ds}
\begin{pmatrix}a_0\\ \mathbf b\end{pmatrix}
=
\begin{pmatrix}
h_0&H_{0Q}\\
H_{Q0}&H_Q
\end{pmatrix}
\begin{pmatrix}a_0\\ \mathbf b\end{pmatrix},
\qquad
H_{\mu\nu}=\tilde{\beta}_\nu\delta_{\mu\nu}-i c_{\mu\nu}.
\label{eq:bch-block}
\end{equation}
The block $H_Q$ includes the geometric couplings among the
complementary modes, it is surrounding for fundamental mode. Its propagator satisfies
\[
i\partial_s U_Q(s,t)=H_Q(s)U_Q(s,t),
\qquad
U_Q(t,t)=I.
\]
With only the fundamental mode incident, $\mathbf b(s_i)=0$.
Integrating the complementary equation and substituting the result
into the fundamental-mode equation gives
\begin{align}
\mathbf b(s)
&=-i\int_{0}^{s}U_Q(s,t)H_{Q0}(t)a_0(t)\,dt,
\label{eq:bch-bath}\\
a_0'(s)
&=-ih_0(s)a_0(s)-\int_{0}^{s}K(s,t)a_0(t)\,dt,
\label{eq:bch-feedback}\\
K(s,t)
&=H_{0Q}(s)U_Q(s,t)H_{Q0}(t).
\label{eq:bch-kfb}
\end{align}
The scalar kernel $K(s,t)$ describes excitation of the complementary
modes at $t$, their propagation from $t$ to $s$, and their coupling
back into the fundamental mode at $s$.

\section{Geometrical velocity}

We define the curvature metric and the geometrical velocity as
\begin{equation}
\begin{aligned}
g_{\kappa\kappa}(\kappa)
&=\lvert w\rvert^2
=\bigl\lvert Q_b\,\partial_\kappa\psi_0^R\bigr\rvert^2,\\
v_{\rm geo}(s)
&=\bigl\lvert Q_b\,\partial_s\psi_0^R\bigr\rvert
=\lvert\kappa'(s)\rvert
 \sqrt{g_{\kappa\kappa}[\kappa(s)]}.
\end{aligned}
\label{eq:bch-geometric}
\end{equation}
In terms of the longitudinal coupling coefficients,
\[
v_{\rm geo}^{\,2}
=\mathbf c_{Q0}^{\dagger}G\,\mathbf c_{Q0},
\qquad
G_{\mu\nu}=\langle\psi_\mu^R|\psi_\nu^R\rangle .
\]
where $G$ is the Gram matrix of the right complementary modes.

\section{Nonadiabatic loss of the fundamental mode}
\label{sec:nonadiabatic_loss}

The total fractional power loss from this
channel is therefore
\begin{equation}
L_{\mathrm{excess}}
=
1-|a_0(s_f)|^2.
\label{eq:fundamental_total_loss}
\end{equation}

To isolate the correction caused by inter-subspace coupling, we introduce
the adiabatic reference amplitude
\begin{equation}
a_0^{\mathrm{ad}}(s)
=
\exp\left[
-i\int_{0}^{s}h_0(u)\,du
\right],
\label{eq:adiabatic_reference_amplitude}
\end{equation}

The relative nonadiabatic correction is defined as
\begin{equation}
L_{\mathrm{na, rel}}
=
1-\frac{|a_0(s_f)|^2}{L_{\mathrm{ad}}}
=
1-
\left|
\frac{a_0(s_f)}{a_0^{\mathrm{ad}}(s_f)}
\right|^2.
\label{eq:relative_nonadiabatic_loss}
\end{equation}

Consequently,
\begin{equation}
\begin{aligned}
L_{\mathrm{excess}}
&=
1-L_{\mathrm{ad}}
+
L_{\mathrm{ad}}L_{\mathrm{na, rel}}.
\end{aligned}
\label{eq:relative_absolute_loss}
\end{equation}

Using
$d|a_0^{\mathrm{ad}}|^2/ds
=2\operatorname{Im}h_0\,|a_0^{\mathrm{ad}}|^2$,
the diagonal contribution cancels from the evolution of the normalized
intensity:
\begin{equation}
\frac{d}{ds}
\left(
\frac{|a_0(s)|^2}{|a_0^{\mathrm{ad}}(s)|^2}
\right)
=
-2\,\operatorname{Re}
\int_{0}^{s}
\frac{
a_0^*(s)K(s,t)a_0(t)
}{
|a_0^{\mathrm{ad}}(s)|^2
}\,dt.
\label{eq:normalized_intensity_evolution}
\end{equation}

When the accumulated feedback is perturbatively weak the leading correction is obtained by substituting
$a_0\approx a_0^{\mathrm{ad}}$ inside the integral. Substituting the kernel gives
\begin{equation}
\begin{aligned}
L_{\mathrm{na, rel}}
\approx
2\,\operatorname{Re}
\int_{0}^{s_f}ds
\int_{0}^{s}dt\,
&
H_{0Q}(s)U_Q(s,t)H_{Q0}(t)
\\[-1mm]
&\times
\exp\left[
i\int_t^s h_0(u)\,du
\right].
\end{aligned}
\label{eq:nonadiabatic_loss_blocks}
\end{equation}
Here $H_{Q0}(t)$ excites the complementary subspace,
$U_Q(s,t)$ propagates that excitation, and $H_{0Q}(s)$ describes
its feedback on the fundamental amplitude.
The exponential accounts for the corresponding adiabatic evolution
between $t$ and $s$. Since $h_0$ is generally complex, it includes
both a phase factor and an attenuation ratio.

This approximation is first order in the kernel, or second
order in the coupling between the fundamental mode and its exclusion,
while retaining the full propagator $U_Q$.
It requires the accumulated correction to remain small.

\section{Effective channel}
By analogy with an atom coupled to a cavity \cite{BendFeist2021, BendLonghi2017}, we treat the
complementary waveguide modes as an effective environment for the
fundamental mode in non-Hermitian propagation. We define projectors
\begin{equation}
Q_{\mathrm{rem}}=Q_b-\frac{|w\rangle\langle v|}{\langle v|w\rangle}.
\end{equation}
By construction,
\begin{equation}
Q_{\mathrm{rem}}|w\rangle=0,
\qquad
\langle v|Q_{\mathrm{rem}}=0.
\label{eq:residual_source_feedback}
\end{equation}

Let $j$ label a biorthogonal basis of the remaining subspace.
Its right and left basis vectors satisfy
$Q_{\mathrm{rem}}|\chi_j^R\rangle=|\chi_j^R\rangle$ and
$\langle\chi_j^L|Q_{\mathrm{rem}}=\langle\chi_j^L|$.
Using the fundamental-mode eigenvalue equations and differentiating
the biorthogonality relations gives
\begin{equation}
H_{j0}
=
-i\kappa'\langle\chi_j^L|w\rangle=0,
\qquad
H_{0j}
=
i\kappa'\langle v|\chi_j^R\rangle=0.
\end{equation}
Thus the fundamental mode couples directly only to the effective
channel.  At the same time effective channel is coupled to residual channel by any complex matter. With the normalization
$|\psi_{\mathrm{eff}}^R\rangle=|w\rangle/\sqrt{\langle v|w\rangle}$
and
$\langle\psi_{\mathrm{eff}}^L|=\langle v|/\sqrt{\langle v|w\rangle}$,
we write
$b_{\mathrm{eff}}=\langle\psi_{\mathrm{eff}}^L|\psi_Q\rangle$
and denote the residual amplitudes by $\mathbf b_{\mathrm{rem}}$.
The exact equations then have the block structure

\begin{equation}
\begin{aligned}[t]
&i\frac{d}{ds}
\begin{pmatrix}
a_0\\
b_{\mathrm{eff}}\\
\mathbf{b}_{\mathrm{rem}}
\end{pmatrix}
\\
&\quad =
\begin{pmatrix}
h_0 & i\kappa'\sqrt{\langle v|w\rangle} & 0\\
-i\kappa'\sqrt{\langle v|w\rangle} & h_{\mathrm{eff}}
    & H_{\mathrm{eff,rem}}\\
0 & H_{\mathrm{rem,eff}} & H_{\mathrm{rem}}
\end{pmatrix}
\begin{pmatrix}
a_0\\
b_{\mathrm{eff}}\\
\mathbf{b}_{\mathrm{rem}}
\end{pmatrix}.
\end{aligned}
\end{equation}

The idea of efficient channel is to build exact single-channel closure. A change in curvature excites the complementary field along
\(|w\rangle\). Exact closure requires that this field remain along
\(|w\rangle\) as it propagates and as the direction of \(|w\rangle\)
changes with curvature. The two-dimensional subspace spanned by the
fundamental mode and \(|w\rangle\) is dynamically invariant if and
only if

\begin{equation}
Q_{\mathrm{rem}}\Bigl(
\hat{\mathcal A}|w\rangle
-i\kappa'(s)|\partial_\kappa w\rangle
\Bigr)=0.
\end{equation}

\begin{equation}
Q_{\mathrm{rem}}\hat{\mathcal A}|w\rangle
=
i\kappa'(s)\,Q_{\mathrm{rem}}|\partial_\kappa w\rangle.
\label{eq:single_channel_closure}
\end{equation}
This condition equates the residual component generated by propagation
with the residual component associated with the change in the channel
direction. With fundamental-mode excitation, it ensures that the
residual field remains zero throughout the bend.

Projecting
\begin{align}
\langle\psi_\nu^L|Q_{\mathrm{rem}}
\widehat{\mathcal A}|w\rangle
&=
\langle\psi_\nu^L|\widehat{\mathcal A}|w\rangle
-
\frac{
\langle\psi_\nu^L|w\rangle
\langle v|\widehat{\mathcal A}|w\rangle
}{
\langle v|w\rangle
}
\nonumber\\
&=
\bigl(\widetilde\beta_\nu-\widetilde\beta_{\mathrm{eff}}\bigr)
\langle\psi_\nu^L|w\rangle,
\label{eq:closure_numerator}
\end{align}
where we used
\(\langle\psi_\nu^L|\widehat{\mathcal A}
=\widetilde\beta_\nu\langle\psi_\nu^L|\)
and defined the effective propagation constant as
\begin{equation}
\widetilde\beta_{\mathrm{eff}}
=
\frac{\langle v|\widehat{\mathcal A}|w\rangle}
     {\langle v|w\rangle}.
\label{eq:effective_propagation_constant}
\end{equation}

Expanding \(|w\rangle\) in the biorthogonal eigenbasis of the
complementary subspace \eqref{eq:effective_propagation_constant} gives
\begin{equation}
\widetilde\beta_{\mathrm{eff}}
=
\frac{
\displaystyle\sum_{\mu\neq 0}
\widetilde\beta_\mu
\langle v|\psi_\mu^R\rangle
\langle\psi_\mu^L|w\rangle
}{
\displaystyle\sum_{\mu\neq 0}
\langle v|\psi_\mu^R\rangle
\langle\psi_\mu^L|w\rangle
}.
\label{eq:effective_propagation_constant_modal}
\end{equation}

We got \eqref{eq:single_channel_closure} to be presented as

\begin{equation}
\begin{aligned}[t]
&\bigl(\widetilde{\beta}_{\nu}
      -\widetilde{\beta}_{\mathrm{eff}}\bigr)
 \langle\psi_{\nu}^{L}|\partial_{\kappa}\psi_{0}^{R}\rangle =
\\
&\quad i\kappa'(s)\Biggl[
 \langle\psi_{\nu}^{L}|\partial_{\kappa}^{2}\psi_{0}^{R}\rangle
 -\frac{\langle v|\partial_{\kappa}^{2}\psi_{0}^{R}\rangle}
       {\langle v|w\rangle}
 \langle\psi_{\nu}^{L}|\partial_{\kappa}\psi_{0}^{R}\rangle
 \Biggr],
\end{aligned}
\end{equation}

We collect the terms
common to all \(\nu\ne 0\) in quantity $\Lambda$ which is the same for every mode
\begin{equation}
\Lambda(\kappa)
\equiv
\widetilde\beta_{\mathrm{eff}}-\widetilde\beta_0
-i\kappa'(s)
\frac{\langle v|\partial_\kappa^2\psi_0^R\rangle}
     {\langle v|w\rangle}.
\end{equation}
The closure condition then becomes
\begin{equation}
i\kappa'(s)
\langle\psi_\nu^L|\partial_\kappa^2\psi_0^R\rangle
=
\bigl[
\widetilde\beta_\nu-\widetilde\beta_0-\Lambda(\kappa)
\bigr]
\langle\psi_\nu^L|\partial_\kappa\psi_0^R\rangle,
\qquad \nu\ne 0.
\end{equation}

For each mode with
\(\langle\psi_\nu^L|\partial_\kappa\psi_0^R\rangle\ne 0\),
this condition can also be written as
\begin{equation}
\widetilde\beta_\nu-\widetilde\beta_0
-i\kappa'(s)
\frac{\langle\psi_\nu^L|\partial_\kappa^2\psi_0^R\rangle}
     {\langle\psi_\nu^L|\partial_\kappa\psi_0^R\rangle}
=
\Lambda(\kappa).
\end{equation}
At each curvature, all such modes must give the same value equal to \(\Lambda\). This is a condition for waveguide mode engineering and construction of curvature dependence.

Once $\kappa(s)$ is obtained, the waveguide centerline follows from
\begin{equation}
\theta'(s)=\kappa(s),
\qquad
x'(s)=\cos\theta(s),
\qquad
y'(s)=\sin\theta(s).
\end{equation}

\section{Rescaling rule}

The effective-channel approximation allows us to establish
rescaling rules for bends despite the interferometric nature
of nonadiabatic loss. For a fixed waveguide cross section and
wavelength, consider a family of geometrically similar bends,
where $R$ defines the geometrical scale:
\begin{equation}
s=Ru,
\qquad
\kappa(s)=\frac{\widehat{\kappa}(u)}{R}.
\label{eq:bend_rescaling}
\end{equation}
Here $u$ is the dimensionless arc length and
$\widehat{\kappa}(u)$ is the dimensionless curvature profile,
which remains unchanged under rescaling. Consequently,
\begin{equation}
\frac{d\kappa}{ds}
=
\frac{1}{R^2}\frac{d\widehat{\kappa}}{du}.
\end{equation}

Substituting these expressions into the effective-channel
equations, we obtain

\begin{equation}
i\frac{d}{du}
\begin{pmatrix}
a_0\\
b_{\mathrm{eff}}
\end{pmatrix}
=
\begin{pmatrix}
Rh_0 &
\displaystyle\frac{i}{R}
\frac{d\widehat{\kappa}}{du}\sqrt{\langle v|w\rangle}
\\[3mm]
\displaystyle-\frac{i}{R}
\frac{d\widehat{\kappa}}{du}\sqrt{\langle v|w\rangle}
&
Rh_{\mathrm{eff}}
\end{pmatrix}
\begin{pmatrix}
a_0\\
b_{\mathrm{eff}}
\end{pmatrix}.
\label{eq:rescaled_effective_channel}
\end{equation}

After factoring out the fundamental-mode evolution along diagonal, since $d\widehat{\kappa}/du$ remains invariant for
geometrically similar bends, the rescaling conditions
can be simplified to
\begin{equation}
R\Delta\beta_{\mathrm{eff}},
\qquad
\frac{\sqrt{\langle v|w\rangle}}{R},
\label{eq:rescaling_conditions}
\end{equation}
which must remain invariant as functions of $u$ under
variation of $R$, where $\Delta\beta_{\mathrm{eff}}=h_{\mathrm{eff}}-h_0$.
These conditions preserve the relative complex phase accumulation
and geometric coupling, provided that the effective channel
remains dynamically closed under rescaling.

Preservation of the total loss additionally requires the
adiabatic loss to remain constant, assuming unchanged input and output power
normalization. These conditions are not generally satisfied by geometrical rescaling alone. In practice, however, the adiabatic loss can be treated as constant when its variation is negligible, or its dependence on $R$ can be evaluated independently using a local mode solver, with the diagonal geometric contribution included where necessary.

Treating waveguide width (cross section in general) as a second geometric parameter extends the rescaling theory to the analysis of fabrication robustness. For a given width tolerance, the framework can quantify how systematic width offsets and variations along the propagation path affect bend loss and accumulated phase at each scale.

We can use a mode solver to tabulate the local waveguide modes as functions of curvature and waveguide width. From these data, we compute the propagation and coupling coefficients and reuse them to evaluate rescaled bend profiles within the tabulated curvature range. This approach can be readily combined with evolutionary algorithms and neural network methods~\cite{Karpov2022NJP, Karpov2023}. For a ring resonator with fixed bus–ring coupling, we can vary the bend length to tune the free spectral range and select profiles that preserve the intrinsic round-trip loss required for critical coupling. By including the geometric contribution to the accumulated phase, we can build a 'factory" of bends characterized by length, loss, and phase for use in interferometers and other circuits that require precise optical path-length matching and phase balance.

\section{Loss in Hermitian effective channel approximation}

In the Hermitian limit, assuming dynamical closure of the effective
channel, the geometric coupling coefficients reduce to
\begin{equation}
H_{0Q}^{\mathrm{eff}}(s)
=
i\kappa'(s)\sqrt{g_{\kappa\kappa}(s)},
\qquad
H_{Q0}^{\mathrm{eff}}(s)
=
-i\kappa'(s)\sqrt{g_{\kappa\kappa}(s)}.
\end{equation}
The complementary propagator is then approximated by
\begin{equation}
U_Q^{\mathrm{eff}}(s,t)
=
\exp\left[-i\int_t^s h_{\mathrm{eff}}(u)\,du\right].
\end{equation}
Substituting these expressions into Eq.~(5.9) yields
\begin{equation}
\begin{aligned}
L_{\mathrm{na,rel}}
\approx
2\operatorname{Re}
\int_0^{s_f}ds\int_0^s dt\,
&\kappa'(s)\kappa'(t)
\sqrt{g_{\kappa\kappa}(s)g_{\kappa\kappa}(t)}
\\
&\times e^{-i[\Phi(s)-\Phi(t)]},
\end{aligned}
\end{equation}
where
\begin{equation}
\Phi(s)
=
\int_0^s\Delta\beta_{\mathrm{eff}}(u)\,du,
\qquad
\Delta\beta_{\mathrm{eff}}=h_{\mathrm{eff}}-h_0.
\end{equation}
Since the effective gap is real in the Hermitian limit,
the complex-conjugation symmetry of the integrand allows
using Fubiny theorem the double integral to be rewritten as the squared modulus of a single integral. Furthermore,
$L_{\mathrm{ad}}=1$ implies
$L_{\mathrm{na}}=L_{\mathrm{na,rel}}$, we got
\begin{equation}
L_{\mathrm{na}}
\approx
\left|
\int_0^{s_f}
\frac{d\kappa}{ds}
\sqrt{g_{\kappa\kappa}[\kappa(s)]}
e^{i\Phi(s)}\,ds
\right|^2.
\label{eq:effective_channel_loss}
\end{equation}

For an Euler bend
\[
L_{\mathrm{na}}
=
\left|
\int_{\kappa_i}^{\kappa_f}
\sqrt{g_{\kappa\kappa}(\kappa)}
\exp\!\left[
\frac{i}{\alpha_E}
\int_{\kappa_i}^{\kappa}
\Delta\beta_{\mathrm{eff}}(\kappa')\,d\kappa'
\right]
d\kappa
\right|^2.
\]

It is topological analog of Marcuse kind of formula for power loss due to perturbative wall variation \cite{Marcuse1991, Shi2020, Poulton2006} where loss is expressed via integration of Fourier image of perturbation along radiative mode momentum. Instead of the stochastic kernel that accounts for scattering, we introduce a geometrical-velocity kernel that describes coupling out of the fundamental mode.

\section{Local adiabaticity parameter}

We define local adiabaticity parameter as unwanted orthogonal field with the local fundamental-mode field ratio (phase cumulative contribution is erased), after relevant derivations it can be expressed as:
\begin{equation}
    \eta(s)
    =\frac{v_{\mathrm{geo}}(s)}{\Delta\beta_{\mathrm{eff}}(s)} .
    \label{eq:adiabatic-parameter}
\end{equation}

Using Eq.~(\ref{eq:bch-geometric}), we obtain
\begin{equation}
\eta(s) =
\frac{|\kappa'(s)|\sqrt{g_{\kappa\kappa}[\kappa(s)]}}
     {\Delta\beta_{\mathrm{eff}}(s)}
\ll 1 .
\label{eq:adiabatic-parameter-curvature}
\end{equation}

is measures how rapidly the mode shape changes along a bend, or equivalently with curvature. The local adiabatic criterion is the ratio between the rate of change of the mode shape and the adiabatic gap.

\begin{figure}[htbp]
        \centering
        \includegraphics[width=\DxWidth]{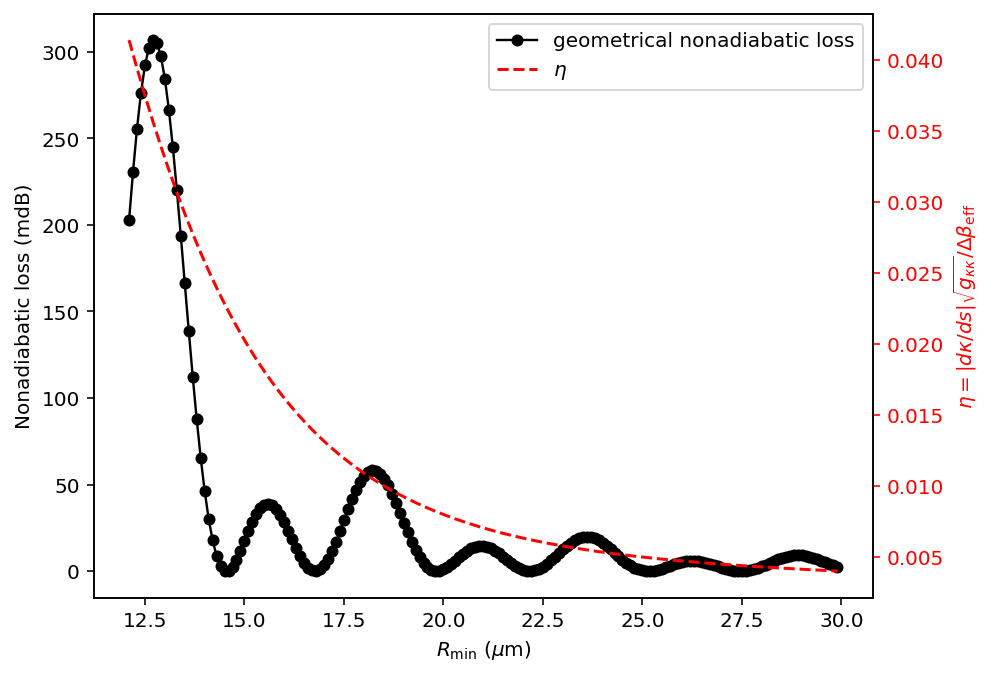}
        \caption{Nonadiabatic loss (black curve) as a function of the minimum
        bend radius for a symmetric $90^\circ$ double-Euler bend in a single-mode
        waveguide, calculated under the Hermitian approximation. The curvature
        reaches its maximum at $45^\circ$ and then decreases symmetrically.
        The red dashed line shows the corresponding adiabaticity parameter.}
    \label{fig:loss400}
\end{figure}

\begin{figure}[htbp]
        \centering
        \includegraphics[width=\DxWidth]{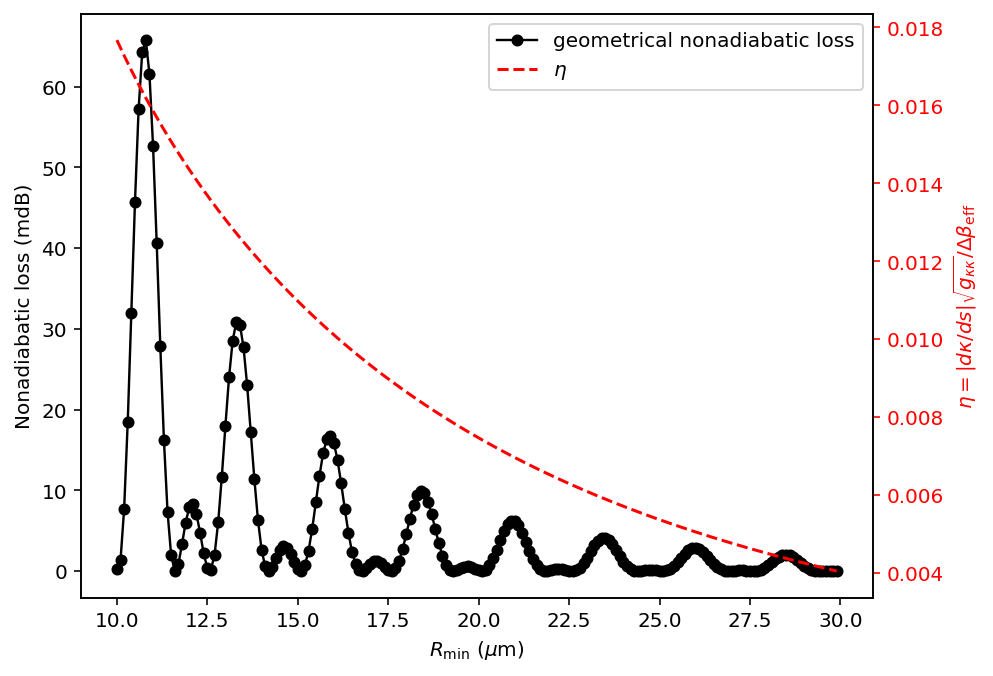}
        \caption{Nonadiabatic loss (black curve) as a function of the minimum
    bend radius for a symmetric $90^\circ$ double-Euler bend in a multimode
    waveguide, calculated under the Hermitian approximation. The curvature
    reaches its maximum at $45^\circ$ and then decreases symmetrically.
    The red dashed line shows the corresponding adiabaticity parameter.}
    \label{fig:loss800}
\end{figure}

Figures \ref{fig:loss400}, \ref{fig:loss800} shows the corresponding nonadiabatic loss predicted within the Hermitian formulation, together with the adiabatic parameter. We calculate geometrical velocity via approach presented in Section \ref{ch:mode-shift}. The nonadiabatic loss exhibits pronounced oscillations as a function of \(R_{\min}\). These oscillations arise from coherent coupling of the fundamental mode to the orthogonal modal subspace, with the accumulated relative phase determining whether the nonadiabatic contributions generated at different positions along the bend interfere constructively or destructively. This case corresponds to matched bend \cite{BendMelloni2004} and shortcut to adiabatically (STA) design principles \cite{Torrontegui2013Shortcuts, GueryOdelin2019STAReview}.

As can be seen, the adiabatic parameter \(\eta\) (red dashed curve) closely follows the envelope of the nonadiabatic loss. While the detailed loss curve exhibits oscillations due to coherent interference, \(\eta\) captures the overall strength of the nonadiabatic coupling and therefore provides a useful local indicator of the expected loss level. In this sense, \(\eta\) serves as a practical design metric: smaller values correspond to a lower envelope of nonadiabatic loss, even though the exact loss at a given bend radius may vary because of phase-dependent interference. We demonstrate deviation of Hermitian approximation from FDTD in Section \ref{sec:fdtd} due to radiative contribution.

\section{Curvature-induced mode deformation}
\label{ch:mode-shift}

In the rigid-shift approximation, the local mode is written as
$\psi_\kappa(\mathrm{x})=\psi[\mathrm{x}-\mathrm{x}_c(\kappa)]$,
where $\mathrm{x}$ is the physical lateral coordinate measured from
the waveguide centerline and $\mathrm{x}_c(\kappa)$ is the mode
centroid. Differentiating at fixed $\mathrm{x}$ gives
\begin{equation}
\frac{\partial \psi_\kappa(\mathrm{x})}{\partial \kappa}
=
-\mathrm{x}_c'(\kappa)\,
\psi'\!\left[\mathrm{x}-\mathrm{x}_c(\kappa)\right],
\end{equation}

For a real profile that decays at the transverse boundaries, the
overlap of the profile with its shift derivative vanishes. The
geometric metric then reduces to
\begin{equation}
g_{\kappa\kappa}
=
\left[\mathrm{x}_c'(\kappa)\right]^2
\frac{
\int \left|\psi'\!\left[\mathrm{x}-\mathrm{x}_c(\kappa)\right]\right|^2
\,d\mathrm{x}
}{
\int \left|\psi\!\left[\mathrm{x}-\mathrm{x}_c(\kappa)\right]\right|^2
\,d\mathrm{x}
}.
\label{eq:gkk-approx-final}
\end{equation}

For a normalized Gaussian profile with a curvature-independent width
parameter $\sigma$,
\begin{equation}
\psi\!\left[\mathrm{x}-\mathrm{x}_c(\kappa)\right]
=
\frac{1}{(\pi\sigma^2)^{1/4}}
\exp\!\left[
-\frac{\left[\mathrm{x}-\mathrm{x}_c(\kappa)\right]^2}{2\sigma^2}
\right],
\end{equation}
we obtain
\begin{equation}
g_{\kappa\kappa}
=
\frac{\left[\mathrm{x}_c'(\kappa)\right]^2}{2\sigma^2}.
\label{eq:gaussian-metric}
\end{equation}

\begin{figure}[htbp]
    \centering
    \includegraphics[width=\DxWidth]{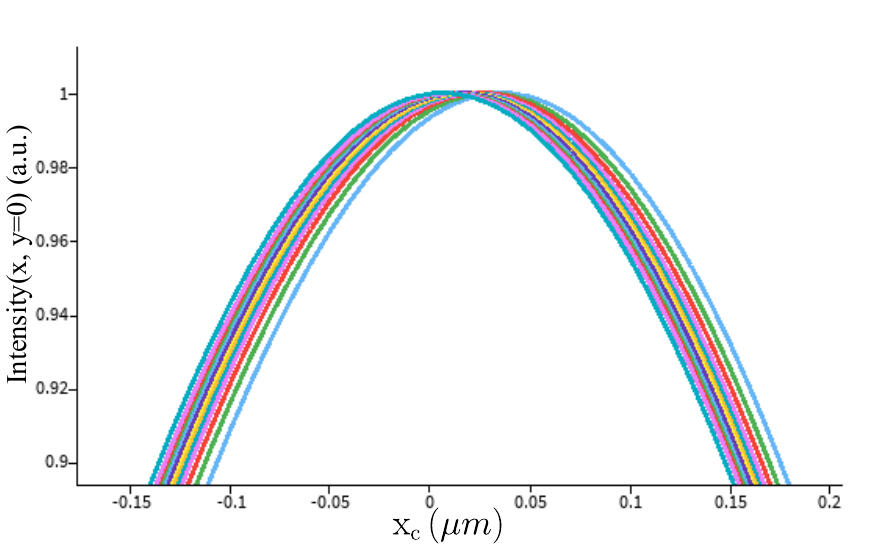}
    \caption{Transverse mode-intensity profiles calculated for different bend radii R using a two-dimensional mode solver.}
    \label{fig:mode_shift}
\end{figure}

\begin{figure}[htbp]
    \centering
    \includegraphics[width=\DxWidth]{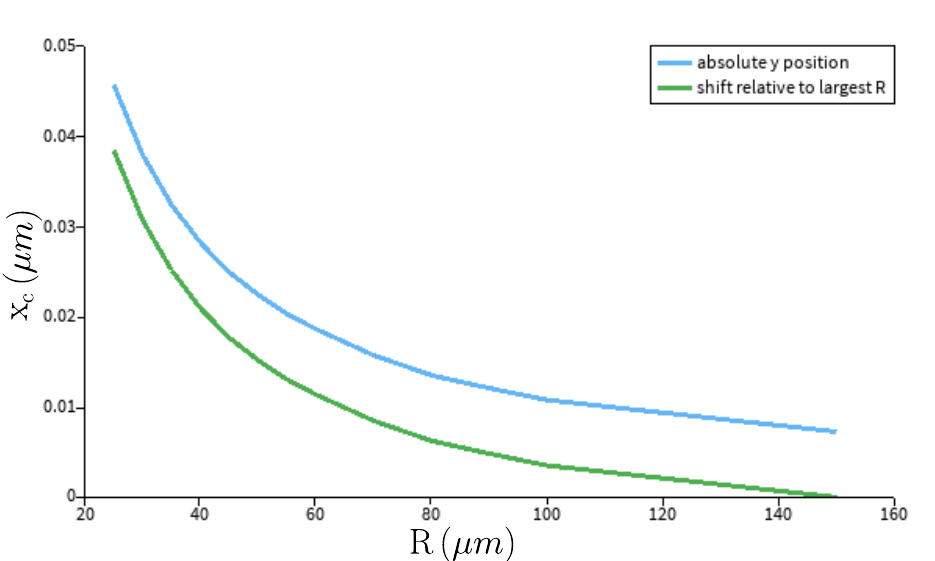}
    \caption{Curvature-induced displacement of the mode centroid.}
    \label{fig:mode_centroid_shift}
\end{figure}

\begin{figure}[htbp]
    \centering
    \includegraphics[width=\DxWidth]{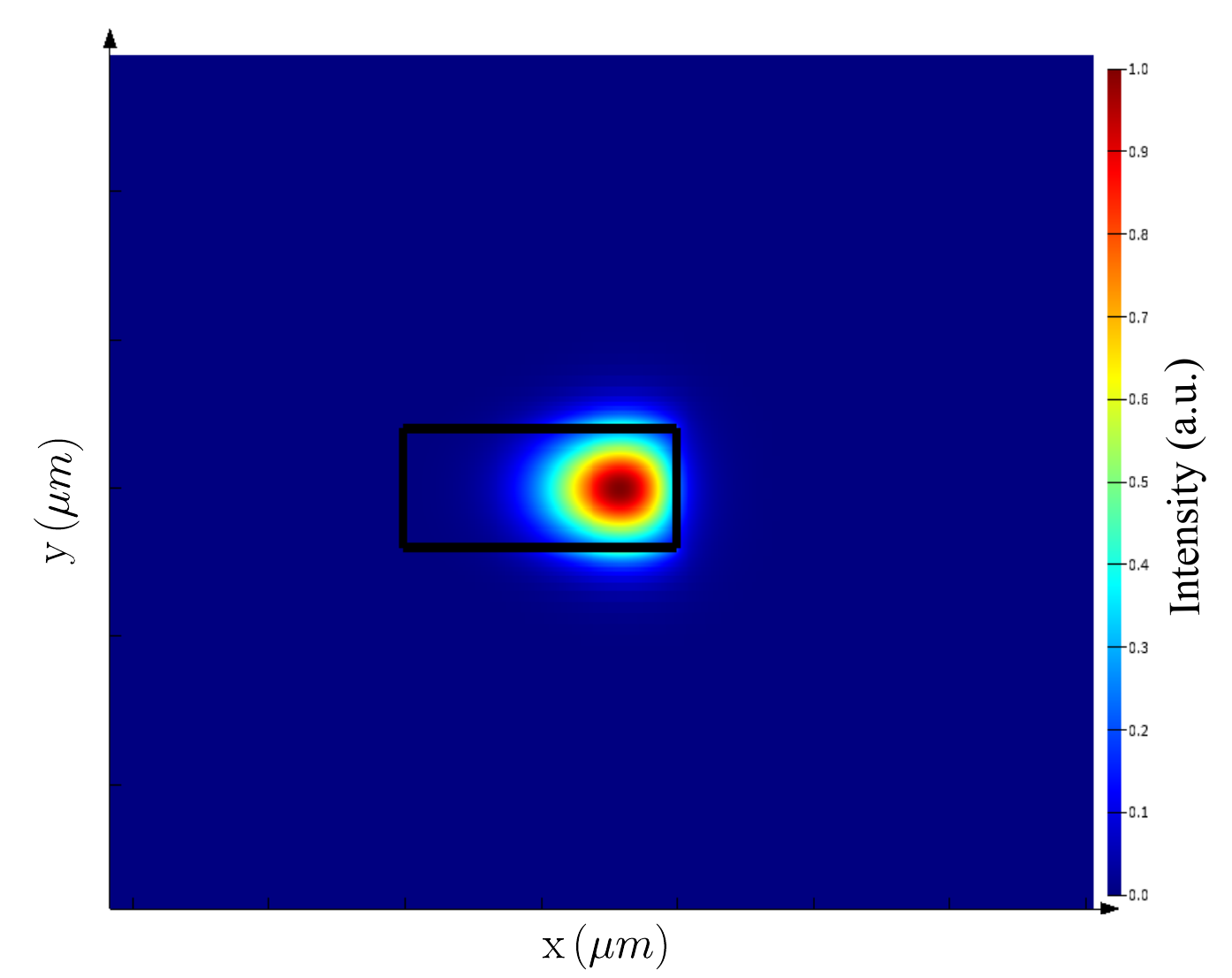}
    \caption{Calculated field distribution of the local bend mode. The modal field is progressively displaced toward the outer side of the bend and exhibits increased transverse spreading.}
    \label{fig:bend_field}
\end{figure}

Figure \ref{fig:mode_shift} shows the mode profiles for different bend radii, demonstrating a smooth and continuous deformation of the field distribution as the curvature changes. The absence of abrupt profile distortions enables robust and accurate extraction of the modal peak position. The extracted mode displacement is presented in Fig. \ref{fig:mode_centroid_shift}, both with respect to a fixed reference coordinate and relative to the largest bend radius. In both cases, the dependence on bend radius is smooth, confirming the stability of the extraction procedure and providing a convenient parameterization of the curvature-induced mode shift. Figure~\ref{fig:bend_field} shows the transverse mode-intensity profile at a small bend radius, calculated with a two-dimensional mode solver. The intensity maximum is displaced toward the outer edge of the waveguide core.

To include both the lateral shift and the change in mode width, we
represent the instantaneous mode in the physical transverse coordinate
$\mathrm{x}$ as
\begin{equation}
\psi_{\kappa}(\mathrm{x})
=
\frac{1}{\sqrt{\sigma_{\mathrm{x}}(\kappa)}}
G\!\left[
\frac{\mathrm{x}-\mathrm{x}_c(\kappa)}
{\sigma_{\mathrm{x}}(\kappa)}
\right],
\end{equation}
where $G$ is a fixed Gaussian-like profile, $\mathrm{x}_c(\kappa)$
is the mode centroid, and $\sigma_{\mathrm{x}}(\kappa)$ is the width
parameter. Differentiating at fixed $\mathrm{x}$ gives
\begin{equation}
\frac{\partial \psi_{\kappa}}{\partial \kappa}
=
-
\frac{d\mathrm{x}_c}{d\kappa}
\frac{\partial \psi_{\kappa}}{\partial \mathrm{x}}
-
\frac{1}{\sigma_{\mathrm{x}}}
\frac{d\sigma_{\mathrm{x}}}{d\kappa}
\left[
\frac{1}{2}\psi_{\kappa}
+
(\mathrm{x}-\mathrm{x}_c)
\frac{\partial \psi_{\kappa}}{\partial \mathrm{x}}
\right].
\end{equation}
The first term describes translation of the mode, while the second
describes the change in its width.
\begin{equation}
\mathrm{x}_c(\kappa)=a_1\kappa+O(\kappa^3),
\qquad
\sigma_{\mathrm{x}}(\kappa)
=\sigma_{\mathrm{x}}(0)+a_2\kappa^2+O(\kappa^4).
\end{equation}
The width-induced contribution to $\partial_\kappa\psi_\kappa$ is smaller
by one power of curvature in the weak-curvature limit.

\section{3D FDTD verification}
\label{sec:fdtd}

\begin{figure}[htbp]
        \centering
        \includegraphics[width=\DxWidth]{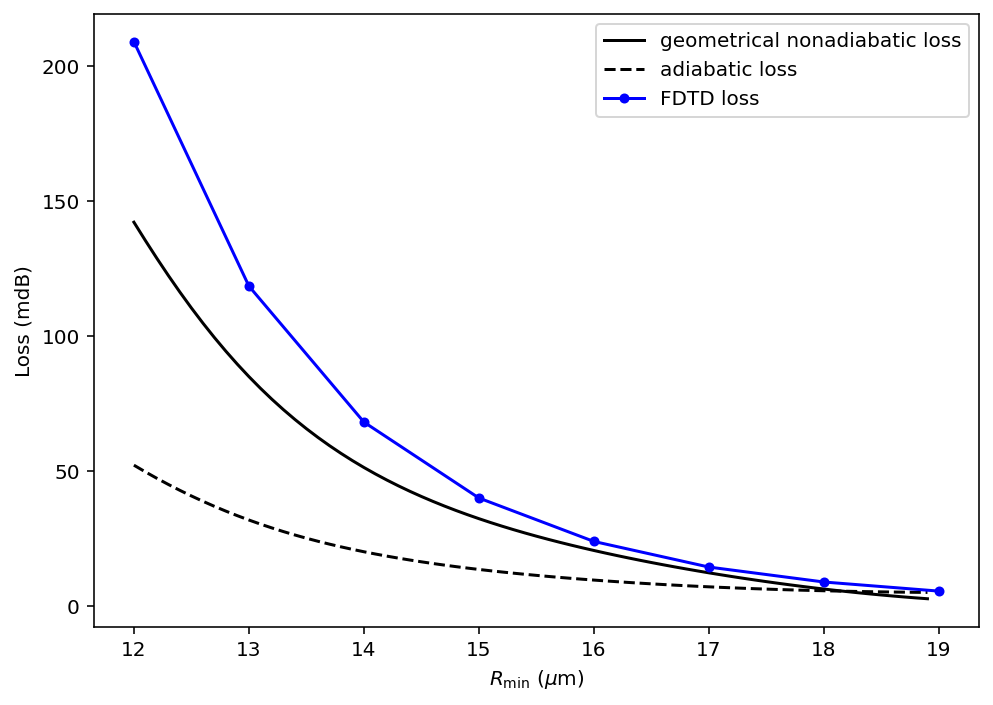}
        \caption{Comparison between the geometrical nonadiabatic loss predicted by the analytical model (black curve), adiabatic loss (black dashed curve) and the total loss obtained from full 3D FDTD simulations (blue curve) for a symmetric $90^\circ$ double-Euler bend. The corresponding adiabatic contribution is presented separately in Fig.~\ref{fig:loss400}. Single-mode waveguide.}
    \label{fig:power400}
\end{figure}

\begin{figure}[htbp]
        \centering
        \includegraphics[width=\DxWidth]{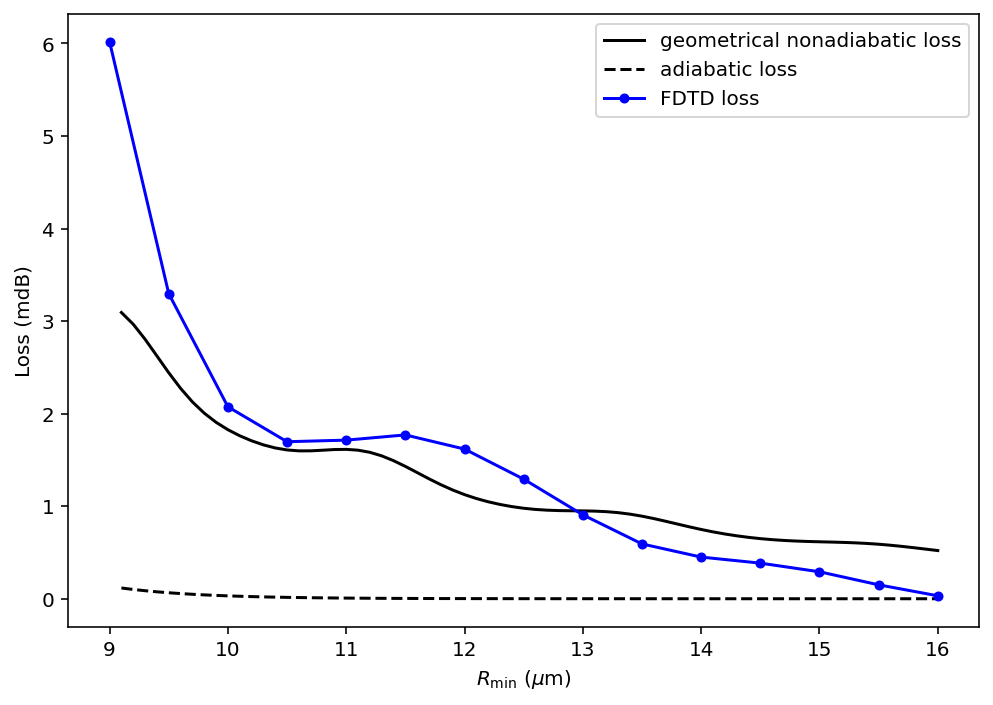}
        \caption{High confinement multy-mode waveguide. Comparison between the geometrical nonadiabatic loss predicted by the analytical model (black curve), adiabatic loss (black dashed curve) and the total loss obtained from full 3D FDTD simulations (blue curve) for a symmetric $90^\circ$ double-Euler bend. The corresponding adiabatic contribution is presented separately in Fig.~\ref{fig:loss800}.}
    \label{fig:power800}
\end{figure}

We use the Ansys Lumerical three-dimensional FDTD solver accelerated on GPU hardware to verify the predictions of the proposed theory. Figures ~\ref{fig:power400}, ~\ref{fig:power800} compare geometrical nonadiabatic loss predicted by the analytical model with the total loss obtained from full 3D FDTD simulations for two representative waveguides. For the calculation of the nonadiabatic contribution, we employ the centered-shift approximation derived in Chapter~\ref{ch:mode-shift}.

For the single-mode waveguide (Fig.~\ref{fig:power400}), both the theoretical and FDTD losses decrease monotonically with increasing minimum bend radius. The coherent shortcut-to-adiabaticity oscillations predicted by the Hermitian formulation are strongly suppressed. Within the present model, this behavior is attributed to the larger influence of the non-Hermitian pole width, which reduces the long-range coherent interference between nonadiabatic contributions generated at different positions along the bend. For multimode waveguide (Fig.~\ref{fig:power800}), the FDTD result exhibits a weak nonmonotonic structure around the region where the geometrical theory predicts coherent nonadiabatic interference. In this regime the effective pole is narrower, allowing the phase coherence responsible for the STA-like oscillatory behavior to remain visible over a larger portion of the bend.

The remaining discrepancy between the analytical theory and FDTD may originate from several effects that are not explicitly included in the reduced model. In particular, the analytical treatment replaces the complete radiative subspace by an effective non-Hermitian description, whereas the FDTD simulation represents radiation in a finite computational domain terminated by perfectly matched layers. The discretization of the radiative continuum, finite spatial resolution, and PML treatment of outgoing fields can therefore introduce additional deviations from the idealized continuum model.

\section{Connection to Berry's transitionless tracking}
\label{sec:berry}

For the fundamental-mode projector $P_b$ defined in Sec.~3, Berry's
transitionless propagation operator is
\cite{Berry2009,Taras2021STA,Ibanez2011}
\begin{equation}
\hat{\mathcal A}_{\mathrm{TT}}
=
\hat{\mathcal A}+\hat{\mathcal A}_{\mathrm{cd}}^{(0)},
\qquad
\hat{\mathcal A}_{\mathrm{cd}}^{(0)}
=
i[\partial_s P_b,P_b].
\label{eq:counterdiabatic_projector}
\end{equation}

Since $\hat{\mathcal A}_{\mathrm{cd}}^{(0)}|\psi_0^R\rangle
=iQ_b|\partial_s\psi_0^R\rangle$ (we keep transitionless only fundamental mode), the geometric velocity for a right mode can be written using $Q_b$ as
\begin{equation}
\begin{aligned}
v_{\mathrm{geo}}^2
&=
\bigl\|Q_b|\partial_s\psi_0^R\rangle\bigr\|^2
-
\bigl|\langle\psi_0^R|Q_b|\partial_s\psi_0^R\rangle\bigr|^2\\
&=
[\kappa'(s)]^2g_{\kappa\kappa}.
\end{aligned}
\end{equation}

\section{Conclusion}

We have developed an adiabatic theory of continuous mode mismatch applicable to waveguide bends with varying curvature. The formulation separates the instantaneous fundamental mode from its complementary modal subspace and characterizes the non-adiabatic loss through a geometric coupling strength. We also establish the connection between this formulation and STA, and adiabatic design approaches. We have derived non-adiabatic loss formula based on the Fubini kind of metric of mode as a function of curvature.

Presented theory can serve as complete quantitative theory of matched bend which include geometrical phase, loss and variation principle. Effective channel gives phase tracking and loss in a simple expression as well establish rescaling rule. Including waveguide width alongside curvature allows the rescaling framework to assess fabrication robustness and longitudinal width design. Furthermore, the rescaling rule accounts for the interferometric nature of nonadiabatic losses, enabling the development of a “factory of bends” with systematically scalable geometries.

We have applied this theory for two kind of waveguides: single mode and strong confinement multitude waveguides. We have verified prediction of the theory by 3D FDTD simulations which evidenced good agreement between theory and numeric. At first glance, this approach may appear inefficient, because it replaces a single full 3D FDTD simulation with many 2D mode-solver calculations followed by integration over the bend. In practice, however, the proposed method is its naturally simple parallelization this is in contrast to full 3D FDTD simulations, where efficient distributed-memory implementation for a single model is considerably more complicated. In contrast to EME, which is employed as a numerical black-box solver, the proposed approach explicitly incorporates the geometric phase, establishes a rescaling rule, and provides a clear physical picture of continuous geometry-induced modal coupling.

\section{Author declaration}
The authors have no conflicts to disclose. Data access possible by request. This research received no specific grant from any funding agency in the public, commercial, or not-for-profit sectors.


\begin{thebibliography}{99}


\bibitem{Taballione2019}
C.~Taballione, T.~A.~W. Wolterink, J.~Lugani, A.~Eckstein, B.~A. Bell,
R.~Grootjans, I.~Visscher, D.~Geskus, C.~G.~H. Roeloffzen, J.~J. Renema,
I.~A. Walmsley, P.~W.~H. Pinkse, and K.-J. Boller,
``8$\times$8 reconfigurable quantum photonic processor based on silicon nitride waveguides,''
\textit{Opt. Express} \textbf{27}, 26842--26857 (2019).

\bibitem{Kovaios2023}
S.~Kovaios \textit{et al.},
``Generalized Mach Zehnder interferometers integrated on Si$_3$N$_4$ waveguide platform,''
\textit{IEEE J. Sel. Top. Quantum Electron.} \textbf{29}, 6101309 (2023).

\bibitem{Armin2023}
F.~Armin, C.~Coia, F.~Nabki, and M.~Ménard,
``Compact silicon nitride interferometers,''
\textit{Opt. Express} \textbf{31}, 16920--16928 (2023).

\bibitem{Shang2017}
K.~Shang, S.~Pathak, C.~Qin, and S.~J.~B. Yoo,
``Low-loss compact silicon nitride arrayed waveguide gratings for photonic integrated circuits,''
\textit{IEEE Photon. J.} \textbf{9}, 6601805 (2017).

\bibitem{Xu2013}
X.~Xu, Z.~Xie, J.~Zheng, J.~Liang, T.~Zhong, M.~Yu, S.~Kocaman,
G.-Q. Lo, D.-L. Kwong, D.~R. Englund, F.~N.~C. Wong, and C.~W. Wong,
``Near-infrared Hong-Ou-Mandel interference on a silicon quantum photonic chip,''
\textit{Opt. Express} \textbf{21}, 5014--5024 (2013).

\bibitem{Silverstone2014}
J.~W. Silverstone, D.~Bonneau, K.~Ohira, N.~Suzuki, H.~Yoshida,
N.~Iizuka, M.~Ezaki, C.~M. Natarajan, M.~G. Tanner, R.~H. Hadfield,
V.~Zwiller, G.~D. Marshall, J.~G. Rarity, J.~L. O'Brien, and M.~G. Thompson,
``On-chip quantum interference between silicon photon-pair sources,''
\textit{Nat. Photon.} \textbf{8}, 104--108 (2014).


\bibitem{Zhou2024APR}
H. Zhou, K. Zhu, and J. Gu,
``APR: Automated photonic integrated circuit detailed routing with curvy waveguide and adaptive crossing insertion,''
arXiv:2410.01260, 2024.

\bibitem{Wu2025DelayMatching}
Y. Wu, Y. Guan, X. Tong, and Y. Ma,
``Automatic routing for photonic integrated circuits under delay matching constraints,''
in \textit{Proc. Design, Automation \& Test in Europe Conference (DATE)}, 2025.







\bibitem{HeiblumHarris1975}
M.~Heiblum and J.~H.~Harris, ``Analysis of curved optical waveguides by conformal transformation,'' \emph{IEEE Journal of Quantum Electronics}, vol.~QE-11, no.~2, pp.~75--83, 1975.

\bibitem{Shi}
C.~T. Shih and S.~Chao,
``Simplified numerical method for analyzing TE-like modes in a three-dimensional
circularly bent dielectric rib waveguide,''
\textit{J. Opt. Soc. Am. B} \textbf{25}, 1031--1037 (2008).

\bibitem{Vogelbacher2019}
F.~Vogelbacher, S.~Nevlacsil, M.~Sagmeister, J.~Kraft,
K.~Unterrainer, and R.~Hainberger,
``Analysis of silicon nitride partial Euler waveguide bends,''
\textit{Optics Express}, vol.~27, no.~22,
pp.~31394--31406, 2019.
doi:~\href{https://doi.org/10.1364/OE.27.031394}
{10.1364/OE.27.031394}.


\bibitem{Yariv1973}
A.~Yariv, ``Coupled-mode theory for guided-wave optics,'' \emph{IEEE Journal of Quantum Electronics}, vol.~9, no.~9, pp.~919--933, 1973.

\bibitem{Huang1994}
W.-P.~Huang, ``Coupled-mode theory for optical waveguides: an overview,'' \emph{Journal of the Optical Society of America A}, vol.~11, no.~3, pp.~963--983, 1994.


\bibitem{Marcuse1991}
D.~Marcuse, \emph{Theory of Dielectric Optical Waveguides}, 2nd~ed. San Diego, CA: Academic Press, 1991.

\bibitem{SnyderLove1983}
A.~W.~Snyder and J.~D.~Love, \emph{Optical Waveguide Theory}. London, U.K.: Chapman and Hall, 1983.


\bibitem{Marcuse1971}
D.~Marcuse,
``Bending losses of the asymmetric slab waveguide,''
\textit{The Bell System Technical Journal}, vol.~50, no.~8, pp.~2551--2563, 1971.
DOI: 10.1002/j.1538-7305.1971.tb02664.x.




\bibitem{Vahala} T.~Chen, H.~Lee, J.~Li, and K.~J. Vahala, ``A general design algorithm for low optical loss adiabatic connections in waveguides,'' \textit{Optics Express}, vol.~20, no.~20, pp.~22819--22829, 2012, doi: \href{https://doi.org/10.1364/OE.20.022819}{10.1364/OE.20.022819}.


\bibitem{Bahadory} M.~Bahadori, M.~Nikdast, Q.~Cheng, and K.~Bergman, ``Universal Design of Waveguide Bends in Silicon-on-Insulator Photonics Platform,'' \textit{Journal of Lightwave Technology}, vol.~37, no.~13, pp.~3044--3054, 2019, doi: \href{https://doi.org/10.1109/JLT.2019.2909983}{10.1109/JLT.2019.2909983}.


\bibitem{Gallagher2003}
D. F. G. Gallagher and T. P. Felici,
``Eigenmode expansion methods for simulation of optical propagation in photonics---pros and cons,''
\textit{Proc. SPIE}, vol. 4987, pp. 69--82, 2003.


\bibitem{Johnson2002}
S.~G.~Johnson, P.~Bienstman, M.~A.~Skorobogatiy, M.~Ibanescu, E.~Lidorikis, and J.~D.~Joannopoulos, ``Adiabatic theorem and continuous coupled-mode theory for efficient taper transitions in photonic crystals,'' \emph{Physical Review E}, vol.~66, 066608, 2002.




\bibitem{Skorobogatiy2002}
M.~Skorobogatiy, S.~A.~Jacobs, S.~G.~Johnson, and Y.~Fink,
``Geometric variations in high index-contrast waveguides: coupled mode
theory in curvilinear coordinates,''
\textit{Optics Express}, vol.~10, no.~21, pp.~1227--1243, 2002.
doi:~\href{https://doi.org/10.1364/OE.10.001227}
{10.1364/OE.10.001227}.


\bibitem{BendChen2019}
W. Chen, Z. Xiong, J. Xu, and Y. Chen,
\emph{Generalized coupled-mode formalism in reciprocal waveguides with
gain, loss, anisotropy, or bianisotropy},
\href{https://doi.org/10.1103/PhysRevB.99.195307}{Phys. Rev. B
\textbf{99}, 195307 (2019)}.



\bibitem{BendGuerra2022}
G. Guerra, S. M. Abokhamis Mousavi, A. Taranta, E. Numkam Fokoua,
M. Santagiustina, A. Galtarossa, F. Poletti, and L. Palmieri,
\emph{Unified coupled-mode theory for geometric and material perturbations
in optical waveguides},
\href{https://doi.org/10.1109/JLT.2022.3167895}{J. Lightwave Technol.
\textbf{40}, 4714--4727 (2022)}.



\bibitem{BendFeist2021}
J. Feist, A. I. Fern\'andez-Dom\'inguez, and F. J. Garc\'ia-Vidal,
\emph{Macroscopic QED for quantum nanophotonics: emitter-centered modes as
a minimal basis for multiemitter problems},
\href{https://doi.org/10.1515/nanoph-2020-0451}{Nanophotonics
\textbf{10}, 477--489 (2021)}.

\bibitem{BendLonghi2017}
S. Longhi, \emph{Non-Hermitian interaction of a discrete state with a
continuum},
\href{https://doi.org/10.1142/S0217979217502496}{Int. J. Mod. Phys. B
\textbf{31}, 1750249 (2017)}.






%
%




\bibitem{Karpov2022NJP}
D.~V. Karpov and P.~Horak,
``Evolutionary algorithm to design high-cooperativity optical cavities,''
\textit{New Journal of Physics},
vol.~24, no.~7, 073028, 2022,
doi: 10.1088/1367-2630/ac7e66.


\bibitem{Karpov2023}
D.~V. Karpov, S. Kurdiumov, and P. Horak,
``Convolutional neural networks for mode on-demand high finesse optical
resonator design,''
\textit{Scientific Reports},
vol.~13, 15567, 2023,
doi: 10.1038/s41598-023-42223-w.




\bibitem{Shi2020}
Y.~Shi, L.~Ma, Y.~Zhuang, and Z.~He,
``Investigation on roughness-induced scattering loss of small-core polymer waveguides for single-mode optical interconnect applications,''
\textit{Optics Express}, vol.~28, no.~26, pp.~38733--38744, 2020.
doi: 10.1364/OE.410283.

\bibitem{Poulton2006}
C.~G.~Poulton, C.~Koos, M.~Fujii, A.~Pfrang, T.~Schimmel, J.~Leuthold, and W.~Freude,
``Radiation modes and roughness loss in high index-contrast waveguides,''
\textit{IEEE Journal of Selected Topics in Quantum Electronics},
vol.~12, no.~6, pp.~1306--1321, 2006.
doi: 10.1109/JSTQE.2006.881648.


\bibitem{BendMelloni2004}
A. Melloni, G. Cusmai, and M. Martinelli,
\emph{Experimental confirmation of matched bends},
\href{https://doi.org/10.1364/OL.29.000465}{Opt. Lett.
\textbf{29}, 465--467 (2004)}.


\bibitem{Torrontegui2013Shortcuts}
E.~Torrontegui, S.~Ib{\'a}{\~n}ez, S.~Mart{\'i}nez-Garaot,
M.~Modugno, A.~del Campo, D.~Gu{\'e}ry-Odelin, A.~Ruschhaupt,
X.~Chen, and J.~G. Muga,
``Shortcuts to adiabaticity,''
in \textit{Advances in Atomic, Molecular, and Optical Physics},
vol.~62, pp.~117--169, Academic Press, 2013,
doi: \href{https://doi.org/10.1016/B978-0-12-408090-4.00002-5}
{10.1016/B978-0-12-408090-4.00002-5}.

\bibitem{GueryOdelin2019STAReview}
D.~Gu{\'e}ry-Odelin, A.~Ruschhaupt, A.~Kiely, E.~Torrontegui,
S.~Mart{\'i}nez-Garaot, and J.~G. Muga,
``Shortcuts to adiabaticity: concepts, methods, and applications,''
\textit{Reviews of Modern Physics}, vol.~91, p.~045001, 2019,
doi: \href{https://doi.org/10.1103/RevModPhys.91.045001}
{10.1103/RevModPhys.91.045001}.


\bibitem{Taras2021STA}
A.~K. Taras, A.~Tuniz, M.~A. Bajwa, V.~Ng, J.~M. Dawes,
C.~G. Poulton, and C.~M. de Sterke,
``Shortcuts to adiabaticity in waveguide couplers--theory and implementation,''
\textit{Advances in Physics: X}, vol.~6, no.~1, p.~1894978, 2021,
doi: \href{https://doi.org/10.1080/23746149.2021.1894978}
{10.1080/23746149.2021.1894978}.

\bibitem{Berry2009}
M.~V.~Berry, ``Transitionless quantum driving,'' \emph{Journal of Physics A: Mathematical and Theoretical}, vol.~42, no.~36, 365303, 2009.


\bibitem{Ibanez2011}
S. Ib\'a\~nez \textit{et al.},
``Shortcuts to adiabaticity for non-Hermitian systems,''
Phys. Rev. A \textbf{84}, 023415 (2011).



\end{thebibliography}
\end{document}